\documentclass[11pt,a4paper]{article}
\usepackage[T1]{fontenc}
\usepackage{lmodern}
\usepackage{microtype}
\usepackage{geometry}
\usepackage{amsmath,amssymb,amsthm,mathtools}
\usepackage{booktabs,tabularx,array}
\usepackage[round,authoryear]{natbib}
\usepackage[colorlinks=true,linkcolor=blue,citecolor=blue,urlcolor=blue]{hyperref}
\usepackage{fancyhdr}
\hypersetup{colorlinks=true,linkcolor=blue,citecolor=blue,urlcolor=blue,
  pdftitle={Measuring Change in Income Inequality},
  pdfauthor={Reza Hajargasht and D. S. Prasada Rao}}
\newtheorem{proposition}{Proposition}

\newcommand{\ind}{\mathcal{I}}

\title{\bfseries\fontsize{14}{16}\selectfont
Measuring Change in Income Inequality:\\
An Axiomatic Approach with Applications to Europe and USA}

\author{
Reza Hajargasht\thanks{Corresponding author. Email: \texttt{r.hajargasht@griffith.edu.au}.}\\[-2pt]
\small Griffith University
\and
D.~S.~Prasada Rao\\[-2pt]
\small University of Queensland
}

\date{October 2026}

\begin{document}
\maketitle

\vspace{0.5em}

\begin{abstract}
\noindent
 While the measurement of income inequality has been studied extensively, the construction of indices specifically designed to measure changes in inequality remains largely unexplored. Changes in inequality are typically reported as percentage changes in an inequality index, making their magnitude dependent on the index's scale. For example, between 1974 and 2001, the US Gini coefficient rose by 14.9{\%}, compared with a 36.8{\%} increase in the Theil index.
 
This paper develops an axiomatic framework for measuring changes in income inequality over time and across populations. We show that the proposed axioms characterize the measure as a ratio and that consistency with a homothetic social welfare ordering uniquely determines its functional form under normalization at perfect equality. We derive the measure for the generalized Gini, Atkinson and generalized entropy families and establish a multiplicative between-group and within-group decomposition for the generalized entropy-based measure. 

Using data from the World Bank's Poverty and Inequality Platform (PIP), we find that the Gini- and Theil-based measures yield similar results for several comparisons. The rise in US inequality between 1974 and 2001 was equivalent to a reduction of approximately 8{\%} in all incomes, compared with 2{\%} between 2002 and 2019. The Theil-based measure indicates that the decline in inequality across 25 EU countries between 2007 and 2018 was equivalent to a 2{\%} increase in all incomes, attributable almost entirely to convergence in mean incomes across member states. We find that the choice of inequality-aversion parameter can affect the magnitude and, in some cases, even the direction of measured inequality change.


\end{abstract}
\newpage

\section{Introduction}
\label{sec:introduction}

Changes in income inequality are usually reported as percentage changes in an
inequality index. According to the World Bank's Poverty and Inequality Platform
(PIP), the Gini coefficient of household income in the United States rose from
0.3534 in 1974 to 0.4060 in 2001, an increase of 14.9{\%}, while the Theil
index estimated from distributions fitted to PIP decile shares rose from 0.2216
to 0.3031, an increase of 36.8{\%}. Although both indices measure changes in inequality over the same period,
the percentage changes are not directly comparable. More importantly, neither provides a direct interpretation of the magnitude of the
change in terms of income or social welfare.

Measuring changes in income inequality is essential for comparing social
welfare over time and across countries. In the framework developed by
\citet{sen1976}, social welfare depends on both mean income and its
distribution. Welfare comparisons therefore require measures of changes in
real incomes and income inequality. While an extensive literature has
developed for measuring changes in real incomes over
time \citep{balk2008,abe2025,cpimanual2020} and purchasing power parities
(PPPs) for comparisons across countries
\citep{kravis1982,rao2013,worldbank2013}, relatively little attention has
been devoted to an axiomatic framework for measuring changes in income
inequality.

This paper develops such a framework for measuring inequality change. We begin by identifying the properties
that a measure of inequality change should satisfy. In addition to the
standard invariance and transfer properties, we impose transitivity,
requiring comparisons across multiple periods or countries to be mutually
consistent. We show that these properties are necessary and sufficient for
the measure to take the form of a ratio of a positive function evaluated at
the two income vectors. This characterizes the form of the measure but
leaves its scale undetermined.

To obtain an economically meaningful measure, we link the index to a social
welfare ordering and the notion of equally distributed equivalent (EDE)
income \citep{kolm1969,atkinson1970}. We show that the social welfare ordering
uniquely determines the scale of the measure, which takes the form of the
ratio of mean income to welfare-equivalent income in the comparison
income vector relative to the base income vector. The resulting measure
expresses a change in inequality as an equivalent proportional change in
everyone's income. For example, an index value of 1.10 indicates a welfare loss
equivalent to a 9.1{\%} reduction in everyone's income. It also provides
a direct link between income growth, inequality change, and social welfare:
the ratio of welfare-equivalent incomes in the comparison and base
income vectors equals the corresponding ratio of mean incomes divided by
the index of inequality change.

We derive the measure for three widely used families of inequality indices:
the generalized Gini \citep{donaldson1980,yitzhaki1983}, Atkinson
\citep{atkinson1970}, and generalized entropy
\citep{shorrocks1980,cowell1980} families. We also show that the generalized entropy-based measure admits
a multiplicative decomposition into between-group and within-group
components.

We use the proposed framework to investigate changes in income inequality in the United States, differences in inequality across countries, and the evolution of inequality within the European Union. For
the United States, the Gini- and Theil-based measures yield remarkably
similar results despite the large discrepancy in percentage changes in the
underlying indices. Both indicate that the rise in inequality between 1974
and 2001 was equivalent to a reduction of approximately 8{\%} in all
incomes, offsetting about a quarter of log mean-income growth. The results show that the choice of inequality-measure parameters can
substantially affect the magnitude of measured inequality changes and, when
Lorenz curves cross, their direction. For the European Union, the
decomposition reveals that the decline in EU-wide inequality between 2007
and 2018 was driven almost entirely by convergence in mean incomes across
member states.

The remainder of the paper is organized as follows.
Section~\ref{sec:ratio} develops the axiomatic framework and characterizes
the admissible measures of inequality change.
Section~\ref{sec:meaning} establishes the welfare interpretation and
derives the measure for the generalized Gini, Atkinson, and generalized
entropy families. Section~\ref{sec:application} presents the empirical
applications, and Section~\ref{sec:conclusion} concludes.
\section{The form of a measure of inequality change}
\label{sec:ratio}
\subsection{An axiomatic framework for measuring inequality change}
Let $x=(x_1,\dots,x_N)$ denote a vector of strictly positive incomes
for a population of $N$ individuals, with mean
$\mu(x)=N^{-1}\sum_{i=1}^N x_i$. The income vectors being compared may
have different population sizes. A measure of inequality change
$\ind(x,y)>0$ compares a base income vector $x$ with a comparison
income vector $y$, which may refer to the same country at a later date
or to another country; $\ind(x,y)>1$ indicates that inequality is higher
in $y$. We require five properties.

\medskip
\noindent\textbf{Axiom 1 (Transitivity).} The first axiom is transitivity,
\begin{equation*}
\ind(x,z) = \ind(x,y)\,\ind(y,z) \quad \text{for all } x,y,z, \tag{A1}
\end{equation*}
which ensures that the comparison of $x$ with $z$ is the same whether it is made directly or through an intermediate income vector.

The next three properties are standard in inequality measurement.

\medskip
\noindent\textbf{Axiom 2 (Scale invariance).}
\begin{equation*}
\ind(x,\lambda x) = 1 \quad \text{for all } \lambda>0. \tag{A2}
\end{equation*}

\noindent\textbf{Axiom 3 (Population invariance).}
\begin{equation*}
\ind\bigl(x,x^{[r]}\bigr) = 1, \tag{A3}
\end{equation*}
where $x^{[r]}$ replicates each income $r$ times, for any positive integer $r$.

\noindent\textbf{Axiom 4 (Anonymity).}
\begin{equation*}
\ind(Px,Qy) = \ind(x,y) \quad \text{for all permutations } P \text{ and } Q. \tag{A4}
\end{equation*}

The final axiom is the transfer principle.

\medskip
\noindent\textbf{Axiom 5 (Transfer).} If $y$ is obtained from $x$ by a strictly positive transfer from a richer to a poorer person that does not reverse their ranks, then
\begin{equation*}
\ind(x,y) < 1. \tag{A5}
\end{equation*}

\subsection{Characterization of the index of inequality change}
\begin{proposition}\label{prop:ratio}
A measure of inequality change satisfies (A1)--(A5) if and only if
\begin{equation}\label{eq:ratio}
\ind(x,y)=\frac{\theta(y)}{\theta(x)}
\end{equation}
for a positive function $\theta$ that is symmetric, invariant to
proportional changes in incomes and to replication of the population, and
strictly decreasing under the transfers in (A5). The function $\theta$ is
unique up to a positive multiple. With the normalization $\theta=1$ at
perfect equality, $\theta(x)>1$ for every income vector with unequal incomes.
\end{proposition}

\begin{proof}
Setting $x=y=z$ in (A1) gives $\ind(x,x)=1$, and setting $z=x$ gives
$\ind(y,x)=1/\ind(x,y)$. Let $e$ be the one-person income vector with income
one and define $\theta(x)=\ind(e,x)$, the inequality of $x$ relative to
perfect equality. By (A1), $\ind(e,y)=\ind(e,x)\,\ind(x,y)$, which gives
\eqref{eq:ratio}. The properties of $\theta$ follow from those of $\ind$;
scale invariance, for example, gives
$\theta(\lambda x)/\theta(x)=\ind(x,\lambda x)=1$. An income vector with equal incomes is a replication of $e$ with all incomes rescaled, so
$\theta=1$ at perfect equality. Any income vector with unequal incomes can be transformed into the vector
with equal incomes and the same mean and population by a finite sequence
of progressive transfers satisfying (A5), each of which strictly decreases
$\theta$. Since $\theta=1$ at perfect equality, $\theta>1$ whenever incomes
are unequal. Conversely, any $\theta$ with these properties defines,
through \eqref{eq:ratio}, a measure that satisfies (A1)--(A5). Finally, if
$\tilde\theta$ also represents $\ind$, then
$\tilde\theta(x)/\tilde\theta(e)=\theta(x)/\theta(e)$ for all $x$, so
$\tilde\theta$ is proportional to $\theta$.
\end{proof}

Proposition~\ref{prop:ratio} restricts the form of the measure but leaves
$\theta$ largely unrestricted. If $J$ is an inequality index that is zero
at perfect equality, such as the Gini coefficient $G$ or the Theil index
$T$, and $h$ is a strictly increasing function with $h(0)=1$, then
$\theta=h(J)$ satisfies the conditions of the proposition, provided $J$
satisfies the stated invariance and strict transfer properties. The ratios
$(1+G(y))/(1+G(x))$, $e^{G(y)-G(x)}$ and $e^{2(T(y)-T(x))}$ are therefore all
admissible. The ratio $G(y)/G(x)$, on which the usual percentage change is
based, is defined when neither income vector has equal incomes, but is not admissible
on the full domain because it fails positivity or is undefined at perfect
equality. Strictly increasing transformations of an inequality index preserve the
inequality ranking of income vectors but may produce different magnitudes
and rankings of inequality changes. Measures based on different indices
need not agree on the inequality ranking of income vectors. Properties (A1)--(A5) give
no reason to prefer one admissible scale to another.
Section~\ref{sec:meaning} shows that the scale is determined once the
measure is required to be consistent with a social welfare ordering.

\section{Welfare-equivalent income and three families of measures}
\label{sec:meaning}

\subsection{Welfare-equivalent income}
\label{sec:wei}

Let $W(x)$ denote a social welfare function defined over vectors of
strictly positive incomes. We assume that $W$ is continuous, symmetric,
invariant to replication of the population, and strictly increasing under
the progressive transfers specified in (A5). The latter three properties
are standard in welfare-based inequality measurement \citep[Chapter 3]{sen1973}.
We also assume that welfare is strictly increasing with income along the
line of equality and that the welfare associated with any income vector can be attained
by a vector in which all individuals receive the same strictly positive income.

Let $c\mathbf{1}$ denote the income vector in which each of the $N$ persons
has income $c$. The last two assumptions ensure that there is a unique
positive income $\xi(x)$ such that
\begin{equation}\label{eq:xi}
W\bigl(\xi(x)\mathbf{1}\bigr)=W(x).
\end{equation}
Following \citet{kolm1969}, \citet{atkinson1970} and \citet[p.~42]{sen1973},
we refer to $\xi(x)$ as welfare-equivalent income (also known as equally
distributed equivalent income). It is the income per person that, if
distributed equally, would yield the same social welfare as the actual
income vector.

Three properties of $\xi$ are relevant here. First, because welfare is
strictly increasing along the line of equality and invariant to population
replication, $\xi$ represents the welfare ordering: $W(x)\ge W(y)$ if
and only if $\xi(x)\ge\xi(y)$, even when the population sizes differ.
Second, $\xi(c\mathbf{1})=c$; for any income vector with unequal incomes, $\xi(x)<\mu(x)$,
since equalizing incomes at a given mean strictly increases welfare.
Third, for consistency with the scale invariance of inequality measurement,
we assume that the welfare ordering is homothetic \citep[p.~257]{atkinson1970}.
It follows from \eqref{eq:xi} that
$W(\lambda\xi(x)\mathbf{1})=W(\lambda x)$ and hence, by uniqueness,
$\xi(\lambda x)=\lambda\xi(x)$ for every $\lambda>0$.

We define the welfare-based inequality factor as the ratio of mean income
to welfare-equivalent income:
\begin{equation}\label{eq:theta}
\theta(x)=\frac{\mu(x)}{\xi(x)}.
\end{equation}
The numerator is mean income, and the
denominator is the income that, if received by every individual, would
yield the same social welfare as $x$. Their ratio expresses
the welfare cost of inequality in multiplicative terms. The following
proposition establishes the properties of this factor, its interpretation
as an income compensation factor, and its uniqueness among normalized
admissible factors for which mean income divided by the factor represents
the social welfare ordering.

\begin{proposition}\label{prop:unique}
Let $W$ satisfy the assumptions above and let $\theta$ be defined by
\eqref{eq:theta}. Then:
\begin{enumerate}
\item $\theta(x)\geq 1$, with equality if and only if all incomes in $x$
are equal. The function $\theta$ is symmetric, invariant to proportional
changes in incomes and to replication of the population, and strictly
decreasing under the progressive transfers specified in (A5).
\item $\theta(x)$ is the unique positive scalar $\lambda$ satisfying
\[
W(\lambda x)=W(\mu(x)\mathbf{1}).
\]
\item Among the functions satisfying the conditions of
Proposition~\ref{prop:ratio} and normalized to one at perfect equality,
$\theta$ is the only one for which $\mu/\theta$ represents the same social
welfare ordering as $W$.
\end{enumerate}
\end{proposition}

\begin{proof}
For the first claim, $\xi(x)>0$ and $\xi(x)\leq\mu(x)$, with equality
if and only if all incomes are equal, so $\theta(x)\geq1$ with the stated
equality condition. Symmetry and population invariance follow from the
corresponding properties of $\mu$ and $\xi$; for $\xi$, these follow from
those of $W$ and its unique equal-income equivalent. Since both $\mu$ and
$\xi$ are homogeneous of degree one, $\theta(\lambda x)=\theta(x)$ for
all $\lambda>0$. A progressive transfer leaves $\mu$ unchanged and
strictly increases $W$, and hence $\xi$. Therefore, it strictly decreases
$\theta$.

For the second claim, homotheticity implies that
$W(\lambda x)=W(\lambda\xi(x)\mathbf{1})$ for every $\lambda>0$.
Strict monotonicity along the line of equality implies
\[
W(\lambda x)=W(\mu(x)\mathbf{1})
\quad\Longleftrightarrow\quad
\lambda\xi(x)=\mu(x).
\]
Thus the unique such scalar is $\lambda=\mu(x)/\xi(x)=\theta(x)$.

For the third claim, $\mu/\theta=\xi$ represents $W$. Suppose
$\tilde\theta$ satisfies the stated conditions and normalization and
$\mu/\tilde\theta$ also represents $W$. Since $x$ and
$\xi(x)\mathbf{1}$ yield the same social welfare, they must yield the
same value of $\mu/\tilde\theta$. Hence
\[
\frac{\mu(x)}{\tilde\theta(x)}
=\frac{\xi(x)}{\tilde\theta(\xi(x)\mathbf{1})}
=\xi(x),
\]
where the last equality follows from the normalization at perfect
equality. It follows that $\tilde\theta(x)=\mu(x)/\xi(x)=\theta(x)$
for every $x$.
\end{proof}

Proposition~\ref{prop:unique}(2) shows that $\theta(x)-1$ is the proportional increase
in every income required to compensate for the welfare loss associated
with inequality, relative to perfect equality at the original mean.
Equivalently,
\begin{equation}\label{eq:abbrev}
\xi(x)=\frac{\mu(x)}{\theta(x)},\qquad
\log\xi(x)=\log\mu(x)-\log\theta(x).
\end{equation}
Substitution into \eqref{eq:ratio} gives
\begin{equation}\label{eq:change_welfare}
\ind(x,y)=\frac{\mu(y)/\mu(x)}{\xi(y)/\xi(x)}.
\end{equation}

Equation~\eqref{eq:change_welfare} gives the measure of inequality change a direct welfare interpretation. Let
$\tilde x=[\mu(y)/\mu(x)]\,x$ denote the income vector with the relative
incomes of $x$ and the mean of $y$. Because $\xi$ is homogeneous of degree
one and $\theta(\tilde x)=\theta(x)$,
\begin{equation}\label{eq:equiv}
\xi(y)=\frac{\xi(\tilde x)}{\ind(x,y)} .
\end{equation}
Society is therefore indifferent between $y$ and the income vector obtained
by multiplying every income in $\tilde x$ by $1/\ind(x,y)$. In terms of social welfare, the change in
relative incomes from $x$ to $y$ is equivalent to a uniform proportional
change of $1/\ind(x,y)-1$ in all incomes; a
value of $1.10$ corresponds to a uniform reduction of 9.1{\%}.
Equivalently, $\ind(x,y)-1$ is the proportional increase in all incomes
that would compensate for the change in inequality. Because $\xi$ is
homogeneous of degree one, this valuation does not depend on the level of
income at which it is made: evaluating the change in relative incomes at
the mean of $x$ rather than at the mean of $y$ gives the same factor.

Writing \eqref{eq:theta} for $x$ and $y$ also gives
\begin{equation}\label{eq:welfare}
\frac{\xi(y)}{\xi(x)}=\frac{\mu(y)/\mu(x)}{\ind(x,y)} .
\end{equation}
The ratio of welfare-equivalent incomes, $\xi(y)/\xi(x)$, is thus the ratio
of mean incomes, $\mu(y)/\mu(x)$, divided by $\ind(x,y)$.
In logarithms, $\log\ind(x,y)$ is the part of log mean-income growth
that is not reflected in log welfare-equivalent income growth. When mean
income and inequality both increase, the ratio of $\log\ind(x,y)$ to log
mean-income growth measures the proportion of that growth offset by the
increase in inequality.

The measure depends on the form of the welfare function. We consider three families,
each indexed by a parameter that determines the weight given to incomes at different
levels. Their welfare-equivalent incomes are
summarized in Table~\ref{tab:families}, where
$M_r(x)=[N^{-1}\sum_ix_i^r]^{1/r}$ denotes the power mean of order $r$ and
$M_0$ is the geometric mean.

\begin{table}[!htb]
\centering
\caption{Welfare-equivalent income in the three families}
\label{tab:families}
\small
\begin{tabular}{@{}llll@{}}
\toprule
Family & Welfare-equivalent income $\xi$ & Parameter & Special cases\\
\midrule
Generalized Gini & $\int_0^1\delta(1-p)^{\delta-1}Q(p)\,dp$ & $\delta>1$ & $\delta=2$: $\mu(1-G)$\\[3pt]
Atkinson & $M_{1-\varepsilon}$ & $\varepsilon>0$ & $\varepsilon=1$: $M_0$\\[3pt]
Generalized entropy & $\mu\exp(-\mathrm{GE}_\alpha)$ & $\alpha\in\mathbb{R}$ & $\alpha=0$: $M_0$;\ $\alpha=1$: $\mu e^{-T}$\\
\bottomrule
\end{tabular}

\smallskip
\parbox{\textwidth}{\footnotesize $Q(p)$ is the income at rank $p$, with
incomes ranked from lowest to highest; $M_r$ is the power mean of order
$r$; $G$ and $T$ are the Gini coefficient and the Theil index.
The generalized entropy indices at $\alpha=0$ and $\alpha=1$ are defined by continuity.}
\end{table}

\subsection{The generalized Gini family}

The generalized Gini index proposed by
\citet{donaldson1980} and \citet{yitzhaki1983} is based on a social welfare
function that assigns weights to incomes according to their rank in the
income vector. Let $Q_x(p)$ denote the empirical quantile function of $x$, with
$p$ measured from the lowest to the highest income. The welfare
function is
\[
W_\delta(x)=\int_0^1\delta(1-p)^{\delta-1}Q_x(p)\,dp,
\qquad \delta>1.
\]
The weighting function $\delta(1-p)^{\delta-1}$ integrates to one and is
decreasing in $p$, so that lower-ranked incomes receive greater welfare weight. Increasing $\delta$ gives greater
relative weight to lower-ranked incomes. For a
population of size $N$, the weight assigned to the $i$-th lowest income is
$[(N-i+1)^\delta-(N-i)^\delta]/N^\delta$.

Since the weights sum to one, $W_\delta(c\mathbf{1})=c$. It follows from
\eqref{eq:xi} that welfare-equivalent income is
$\xi_\delta(x)=W_\delta(x)$. The corresponding generalized Gini index
is defined as
\[
G_\delta(x)=1-\frac{W_\delta(x)}{\mu(x)}.
\]
Using $L_x(p)=\mu(x)^{-1}\int_0^p Q_x(u)\,du$, where $L_x$ is the
Lorenz curve of $x$, integration by parts gives the equivalent expression
\[
1-G_\delta(x)=\delta(\delta-1)\int_0^1(1-p)^{\delta-2}L_x(p)\,dp.
\]

Applying Proposition~\ref{prop:unique} to this welfare function, we obtain
\begin{equation}\label{eq:sgini}
\theta_\delta(x)=\frac{\mu(x)}{\xi_\delta(x)}
=\frac{1}{1-G_\delta(x)}.
\end{equation}
The measure of inequality change in \eqref{eq:ratio} is therefore
\begin{equation}\label{eq:sgini_change}
\ind_\delta(x,y)=\frac{1-G_\delta(x)}{1-G_\delta(y)}.
\end{equation}

For $\delta=2$, the index $G_2$ is the ordinary Gini coefficient $G$,
and welfare-equivalent income is $\xi_2(x)=\mu(x)[1-G(x)]$, the welfare
function proposed by \citet{sen1976}. At the boundary $\delta=1$, all
incomes receive equal weight and $\xi_1(x)=\mu(x)$. The measure then
equals one for all comparisons and does not satisfy the strict transfer
principle (A5). As $\delta\to\infty$, welfare-equivalent income tends
to the lowest income in the vector.

\subsection{The Atkinson family}

The social welfare function underlying the Atkinson index is given by \citep{atkinson1970}:
\[
W_\varepsilon(x)=\frac{1}{N}\sum_{i=1}^N u_\varepsilon(x_i),
\qquad
u_\varepsilon(c)=
\begin{cases}
\dfrac{c^{1-\varepsilon}}{1-\varepsilon}, & \varepsilon\ne 1,\\[4pt]
\log c, & \varepsilon=1,
\end{cases}
\]
where $\varepsilon>0$ is the parameter of inequality aversion. The
marginal utility of income $c$ is $u'_\varepsilon(c)=c^{-\varepsilon}$.
For any two incomes $a<b$, the ratio of their marginal welfare weights
is $(b/a)^\varepsilon$. Increasing $\varepsilon$ therefore increases the
relative weight attached to an additional unit of income received by the
poorer person.

Since $W_\varepsilon(c\mathbf{1})=u_\varepsilon(c)$, the definition of
welfare-equivalent income in \eqref{eq:xi} gives
\[
u_\varepsilon(\xi_\varepsilon(x))
=\frac{1}{N}\sum_{i=1}^N u_\varepsilon(x_i).
\]
Solving for $\xi_\varepsilon(x)$ yields
\begin{equation}\label{eq:atk}
\xi_\varepsilon(x)=M_{1-\varepsilon}(x)=
\begin{cases}
\displaystyle\left[\frac{1}{N}\sum_{i=1}^N x_i^{1-\varepsilon}\right]^{1/(1-\varepsilon)},
& \varepsilon\ne 1,\\[6pt]
\displaystyle\exp\left(\frac{1}{N}\sum_{i=1}^N\log x_i\right),
& \varepsilon=1.
\end{cases}
\end{equation}
Thus welfare-equivalent income is the power mean of order
$1-\varepsilon$, with the geometric mean obtained at $\varepsilon=1$.

Applying Proposition~\ref{prop:unique}, the inequality factor for this
welfare function is $\theta_\varepsilon(x)=\mu(x)/\xi_\varepsilon(x)$.
The Atkinson index $A_\varepsilon(x)$ measures the proportion of mean income
that could be forgone by moving to perfect equality without changing social
welfare \citep{atkinson1970}:
\[
A_\varepsilon(x)=1-\frac{\xi_\varepsilon(x)}{\mu(x)}.
\]
Consequently, $\theta_\varepsilon(x)=1/[1-A_\varepsilon(x)]$.
Substitution into \eqref{eq:ratio} gives the measure of inequality change
\begin{equation}\label{eq:atk_change}
\ind_\varepsilon(x,y)=\frac{1-A_\varepsilon(x)}{1-A_\varepsilon(y)}.
\end{equation}

At the boundary $\varepsilon=0$, the welfare function reduces to mean
income, so that $\xi_0(x)=\mu(x)$ and $\ind_0(x,y)=1$ for all comparisons.
The measure therefore does not satisfy the strict transfer principle (A5).
As $\varepsilon\to\infty$, welfare-equivalent income tends to the lowest
individual income, and
\[
\lim_{\varepsilon\to\infty}\ind_\varepsilon(x,y)
=\frac{\mu(y)}{\mu(x)}\frac{\min_i x_i}{\min_j y_j}.
\]

\subsection{The generalized entropy family}

Let $M_\alpha(x)$ denote the power mean of order $\alpha$,
\[
M_\alpha(x)=\begin{cases}
\left(N^{-1}\sum_{i=1}^N x_i^\alpha\right)^{1/\alpha},&\alpha\ne0,\\[3pt]
\exp\left(N^{-1}\sum_{i=1}^N\log x_i\right),&\alpha=0.
\end{cases}
\]
In particular, $M_1(x)=\mu(x)$ and $M_0(x)$ is the geometric mean.
The generalized entropy index \citep{shorrocks1980,cowell1980} is defined
for $\alpha\notin\{0,1\}$ as
\[
\mathrm{GE}_\alpha(x)=\frac{1}{\alpha(\alpha-1)}
\left[\frac{1}{N}\sum_{i=1}^N
\left(\frac{x_i}{\mu(x)}\right)^\alpha-1\right]
=\frac{[M_\alpha(x)/\mu(x)]^\alpha-1}{\alpha(\alpha-1)}.
\]
The second equality follows from the definition of the power mean.
The limiting indices at $\alpha=0$ and $\alpha=1$ are, respectively,
the mean log deviation and the Theil index:
\[
L(x)=\frac{1}{N}\sum_{i=1}^N\log\frac{\mu(x)}{x_i},
\qquad
T(x)=\frac{1}{N}\sum_{i=1}^N\frac{x_i}{\mu(x)}
\log\frac{x_i}{\mu(x)}.
\]

Following the exponential welfare formulation of \citet{shorrocks1988},
we adopt the generalized entropy-based social welfare function
\[
W_\alpha(x)=\mu(x)\exp[-\mathrm{GE}_\alpha(x)].
\]
Since $\mathrm{GE}_\alpha$ is invariant to proportional changes in incomes,
$W_\alpha$ is homogeneous of degree one. It is continuous, symmetric,
and invariant to replication of the population. At a given mean, a
progressive transfer reduces $\mathrm{GE}_\alpha$ and therefore increases
welfare. Since $\mathrm{GE}_\alpha(c\mathbf{1})=0$, we have
$W_\alpha(c\mathbf{1})=c$. The welfare function thus satisfies the
assumptions of Section~\ref{sec:wei}\footnote{Unlike the generalized Gini and Atkinson welfare functions, the
exponential welfare function need not satisfy strong Pareto monotonicity.
For example, at $\alpha=1$, differentiation gives
\[
\frac{\partial\log\xi_1(x)}{\partial x_i}
=\frac{1+T(x)-\log(x_i/\mu(x))}{N\mu(x)}.
\]
An increase in $x_i$ reduces welfare-equivalent income if
$x_i/\mu(x)>e^{1+T(x)}$. In this case the increase in inequality more
than offsets the increase in mean income. This does not violate the
assumptions of Section~\ref{sec:wei}, which require welfare to increase
with income along the line of equality but do not require it to increase
with every individual income.}, and \eqref{eq:xi} gives
welfare-equivalent income as
\begin{equation}\label{eq:gexi}
\xi_\alpha(x)=\mu(x)\exp[-\mathrm{GE}_\alpha(x)].
\end{equation}
By Proposition~\ref{prop:unique}, the corresponding inequality factor is
\begin{equation}\label{eq:ge}
\theta_\alpha(x)=\frac{\mu(x)}{\xi_\alpha(x)}
=\exp[\mathrm{GE}_\alpha(x)].
\end{equation}
Substituting \eqref{eq:ge} into \eqref{eq:ratio} yields the measure of
inequality change
\begin{equation}\label{eq:ge_change}
\ind_\alpha(x,y)=\exp[\mathrm{GE}_\alpha(y)-\mathrm{GE}_\alpha(x)].
\end{equation}

At $\alpha=0$ and $\alpha=1$, welfare-equivalent income is
$\xi_0(x)=\mu(x)e^{-L(x)}=M_0(x)$ and
$\xi_1(x)=\mu(x)e^{-T(x)}$, respectively. The corresponding measures of
inequality change are
\[
\ind_0(x,y)=e^{L(y)-L(x)},
\qquad
\ind_1(x,y)=e^{T(y)-T(x)}.
\]
The parameter $\alpha$ governs the sensitivity of the measure to transfers at different
income levels, with larger values giving greater
relative weight to transfers among higher incomes. We consider values of
$\alpha$ between 0 and 2 in the empirical application.
For $\alpha<1$ and $\varepsilon=1-\alpha$, the generalized entropy
and Atkinson indices rank income vectors identically. However, the
corresponding measures of inequality change generally differ in magnitude.
The generalized entropy and Atkinson families yield identical measures of
inequality change when $\alpha=0$ and $\varepsilon=1$.

The generalized entropy indices admit an additive decomposition by
population subgroups \citep{shorrocks1980}. For the inequality factors
in \eqref{eq:ge}, this implies a multiplicative decomposition.
Partition the population into groups $g$ with population shares $p_g$,
mean incomes $\mu_g$ and inequality factors $\theta_{\alpha,g}$. Let
$\theta^B_\alpha$ denote the inequality factor of the income vector
obtained by replacing each person's income with the mean income of their
group, so that it measures inequality between groups only.

\begin{proposition}\label{prop:decomp}
For every $\alpha$, the generalized entropy-based inequality factor $\theta_{\alpha}$ satisfies
\begin{equation}\label{eq:decomp}
\theta_\alpha=\theta^B_\alpha\prod_g\theta_{\alpha,g}^{w_g},
\qquad
w_g=p_g\left(\frac{\mu_g}{\mu}\right)^\alpha.
\end{equation}
At $\alpha=0$ the weights are population shares; at $\alpha=1$ they
are income shares. For other values of $\alpha$, the weights need not sum
to one.
\end{proposition}

\begin{proof}
The additive decomposition of generalized entropy is
\[
\mathrm{GE}_\alpha=\mathrm{GE}^B_\alpha+
\sum_g w_g\mathrm{GE}_{\alpha,g},
\]
where $\mathrm{GE}^B_\alpha$ is the generalized entropy index of the
between-group income vector and $\mathrm{GE}_{\alpha,g}$ is the index
within group $g$. Exponentiating both sides and applying \eqref{eq:ge}
to the overall, between-group and within-group income vectors gives
\eqref{eq:decomp}.
\end{proof}

Proposition~\ref{prop:decomp} carries over directly to the measurement of
inequality change. Define the within-group factor as
$\theta^W_\alpha(x)=\prod_g\theta_{\alpha,g}(x)^{w_g(x)}$.
Then the overall measure is the product of the ratios of the
between-group and within-group factors for $x$ and $y$:
\[
\ind_\alpha(x,y)=
\frac{\theta^B_\alpha(y)}{\theta^B_\alpha(x)}
\frac{\theta^W_\alpha(y)}{\theta^W_\alpha(x)}.
\]
The within-group component reflects changes in within-group inequality
as well as changes in the weights assigned to groups.

\section{Application}
\label{sec:application}

\subsection{Data}

The data are obtained from the World Bank's Poverty and Inequality Platform (PIP) \citep{pip}, which provides income and consumption statistics derived from household surveys. For each survey PIP
reports the Gini coefficient computed from the microdata, mean income in
2017 PPP dollars per day, the mean log deviation, the ten decile shares,
and poverty headcount statistics. The remaining inequality indices required
for our analysis are obtained from a generalized beta distribution of the
second kind (GB2) fitted to the decile shares of each survey using the
two-step GMM method of \citet{hajargasht2012}, with the GB2 parameters and
decile boundaries estimated jointly. For the 71 surveys used in Tables~\ref{tab:us}--\ref{tab:eu},
the second step is feasible for 68 surveys; for Namibia (2003), Brazil
(2020) and Colombia (2020), the first-stage estimates are retained because
the first-stage estimates imply infinite second moments. The mean absolute differences
between the fitted and reported Gini coefficients and mean log deviations
are 0.0019 and 0.0085, respectively.
Comparisons over time are confined to periods of comparable surveys identified by PIP.

\subsection{The United States over time}

Table~\ref{tab:us} reports percentage changes in the Gini and Theil indices
for the United States, together with the corresponding measures of
inequality change, $\ind_G=\ind_\delta$ at $\delta=2$ and
$\ind_T=\ind_\alpha$ at $\alpha=1$, for the two periods of comparable surveys, 1974--2001
and 2002--2019.\footnote{The 1993 redesign of the Current Population Survey raised measured
inequality, so part of the change between 1991 and 2001 may reflect the
change in methodology.}

\begin{table}[!htb]
\centering
\caption{Inequality change in the United States}
\label{tab:us}
\small
\begin{tabular}{@{}lrrrrrrr@{}}
\toprule
 & \multicolumn{2}{c}{Change in index (\%)} & \multicolumn{2}{c}{Measure} &
 \multicolumn{3}{c}{Growth and equivalent change (\%)}\\
\cmidrule(lr){2-3}\cmidrule(lr){4-5}\cmidrule(l){6-8}
Period & Gini & Theil & $\ind_G$ & $\ind_T$ & Mean & Welfare-eq. & Equiv.\ change\\
\midrule
1974--1979 & $-2.4$ & $-8.8$ & 0.987 & 0.981 & 8.3  & 9.7  & $+1.3$\\
1979--1986 & 8.3    & 16.2 & 1.046 & 1.033 & 7.0  & 2.3  & $-4.4$\\
1986--1991 & 1.9    & 4.9 & 1.011 & 1.012 & 2.3  & 1.2  & $-1.1$\\
1991--2001 & 6.7    & 23.0 & 1.043 & 1.058 & 17.3 & 12.4 & $-4.1$\\
\textbf{1974--2001} & \textbf{14.9} & \textbf{36.8} & \textbf{1.088} & \textbf{1.085} & \textbf{38.9} & \textbf{27.7} & $\mathbf{-8.1}$\\
\midrule
2002--2007 & 1.1    & 3.6 & 1.008 & 1.011 & 4.2  & 3.4  & $-0.7$\\
2007--2013 & $-0.4$ & $-3.1$ & 0.998 & 0.991 & $-3.0$ & $-2.7$ & $+0.2$\\
2013--2019 & 2.2    & 5.4 & 1.015 & 1.016 & 24.0 & 22.2 & $-1.5$\\
\textbf{2002--2019} & \textbf{2.9} & \textbf{5.9} & \textbf{1.020} & \textbf{1.018} & \textbf{25.4} & \textbf{22.9} & $\mathbf{-2.0}$\\
\bottomrule
\end{tabular}

\smallskip
\parbox{\textwidth}{\footnotesize Change in index: percentage change in the
Gini coefficient or the Theil index. $\ind_G$ uses PIP's microdata Gini
coefficient and $\ind_T$ the Theil index of the fitted distribution. Mean:
growth in mean income. Welfare-eq.: growth in welfare-equivalent income
$\mu(1-G)$. Equiv.\ change: change in all incomes equivalent to the change
in inequality, $100(1/\ind_G-1)$.}
\end{table}

The percentage changes in the two indices differ widely. Over 1974--2001
the Gini coefficient rose by 14.9{\%} and the Theil index by 36.8{\%}, and in most subperiods the percentage change in the Theil index
was several times that in the Gini coefficient. The two measures of inequality change,
in contrast, are close: $1.088$ and $1.085$ over 1974--2001, with an
absolute difference of less than 0.02 in every subperiod. The rise in
inequality over 1974--2001 was equivalent to a reduction of 8{\%} in
all incomes. Mean income grew by 38.9{\%} and welfare-equivalent
income by 27.7{\%}, so that the rise in inequality offset about a
quarter of log mean-income growth, and about two-thirds of it in
1979--1986. Between 2002 and 2019 inequality rose much less, by the
equivalent of a 2{\%} reduction in all incomes, against growth in mean
income of 25{\%}.

\subsection{Comparisons across countries}

Table~\ref{tab:space} compares eleven countries with Sweden, using the
latest PIP income survey for each country between 2017 and 2020.

\begin{table}[!htb]
\centering
\caption{Inequality relative to Sweden, latest income survey}
\label{tab:space}
\small
\setlength{\tabcolsep}{4.5pt}
\begin{tabular}{@{}lrrrrrrrr@{}}
\toprule
 & & \multicolumn{2}{c}{Difference (\%)} & \multicolumn{2}{c}{Measure} &
 & \multicolumn{2}{c}{Sweden $=100$}\\
\cmidrule(lr){3-4}\cmidrule(lr){5-6}\cmidrule(l){8-9}
Country & Year & Gini & Theil & $\ind_G$ & $\ind_T$ & Equiv.\ change (\%) & Mean & Welfare-eq.\\
\midrule
Slovenia       & 2019 & $-16.8$ & $-32.9$ & 0.935 & 0.951 & $+7.0$  & 75.3  & 80.5\\
Norway         & 2019 & $-5.3$  & $-9.0$ & 0.978 & 0.986 & $+2.2$  & 128.3 & 131.2\\
Sweden         & 2019 & 0.0     & 0.0 & 1.000 & 1.000 & 0.0     & 100.0 & 100.0\\
Germany        & 2018 & 8.2     & 20.0 & 1.035 & 1.031 & $-3.4$  & 112.1 & 108.3\\
Canada         & 2017 & 13.7    & 25.1 & 1.060 & 1.039 & $-5.7$  & 113.5 & 107.1\\
Australia      & 2018 & 17.2    & 43.9 & 1.077 & 1.070 & $-7.1$  & 112.0 & 104.0\\
United Kingdom & 2017 & 19.9    & 41.0 & 1.090 & 1.065 & $-8.3$  & 94.9  & 87.1\\
United States  & 2019 & 41.7    & 104.3 & 1.209 & 1.173 & $-17.3$ & 148.8 & 123.1\\
Chile          & 2020 & 53.3    & 213.8 & 1.284 & 1.388 & $-22.1$ & 44.2  & 34.4\\
Mexico         & 2020 & 54.9    & 189.7 & 1.295 & 1.338 & $-22.8$ & 24.2  & 18.7\\
Brazil         & 2020 & 66.8    & 259.6 & 1.383 & 1.489 & $-27.7$ & 36.5  & 26.4\\
Colombia       & 2020 & 84.9    & 334.7 & 1.543 & 1.671 & $-35.2$ & 22.8  & 14.8\\
\bottomrule
\end{tabular}

\smallskip
\parbox{\textwidth}{\footnotesize Difference: percentage difference in the country's Gini coefficient or
Theil index relative to Sweden's. Equiv.\ change:
$100(1/\ind_G-1)$, the change in all incomes equivalent to having the
country's inequality instead of Sweden's. Mean and welfare-equivalent
income $\mu(1-G)$ in 2017 PPP dollars, relative to Sweden.}
\end{table}

The Gini coefficient of the United States is 42{\%} higher than
Sweden's and its Theil index 104{\%} higher; for Brazil the
corresponding figures are 67{\%} and 260{\%}. The discrepancies between the proposed measures, expressed as percentage
deviations from one, are considerably smaller than those between the
percentage differences in the underlying indices. Inequality in the United States relative to Sweden is $1.21$ on the
Gini-based measure and $1.17$ on the Theil-based measure, the former being
equivalent to a reduction of 17{\%} in all US incomes. Mean income in
the United States is 49{\%} higher than in Sweden, but
welfare-equivalent income is only 23{\%} higher. Allowing for
inequality also changes some rankings: Canada has a higher mean income than
Germany but a lower welfare-equivalent income.

\subsection{Sensitivity to inequality-measure parameters}

Table~\ref{tab:params} reports the measure for five comparisons across the
three families and a range of values of their parameters: the
inequality-aversion parameters $\delta$ and $\varepsilon$ and the
sensitivity parameter $\alpha$. All entries are computed from the
fitted distributions, so the Gini-based entries ($\delta=2$) differ
slightly from those in Tables~\ref{tab:us} and~\ref{tab:space}. When the
Lorenz curves of two income vectors do not cross, all members of the three
families agree on the direction of change. When Lorenz curves cross, the direction of inequality change may depend
on the parameter. The magnitude of inequality change may be sensitive to
the parameter even when the Lorenz curves do not cross.

\begin{table}[!htb]
\centering
\caption{The measure of inequality change by family and parameter}
\label{tab:params}
\small
\setlength{\tabcolsep}{5pt}
\begin{tabular}{@{}llrrrrr@{}}
\toprule
 & & \multicolumn{2}{c}{United States} & Namibia & \multicolumn{2}{c}{Relative to Sweden}\\
\cmidrule(lr){3-4}\cmidrule(l){6-7}
Family & Parameter & 1974--2001 & 2002--2019 & 2003--2015 & US & Brazil\\
\midrule
Generalized Gini & $\delta=1.5$ & 1.055 & 1.014 & 0.890 & 1.125 & 1.257\\
                  & $\delta=2$ (Gini) & 1.080 & 1.023 & 0.896 & 1.206 & 1.385\\
                  & $\delta=3$ & 1.103 & 1.033 & 0.935 & 1.312 & 1.524\\
                  & $\delta=4$ & 1.115 & 1.038 & 0.972 & 1.381 & 1.604\\[3pt]
Atkinson & $\varepsilon=0.5$ & 1.035 & 1.009 & 0.909 & 1.081 & 1.172\\
                  & $\varepsilon=1$ & 1.063 & 1.017 & 0.923 & 1.170 & 1.313\\
                  & $\varepsilon=1.5$ & 1.086 & 1.022 & 0.972 & 1.273 & 1.446\\
                  & $\varepsilon=2$ & 1.104 & 1.015 & 1.041 & 1.411 & 1.591\\[3pt]
Generalized entropy & $\alpha=0$ & 1.063 & 1.017 & 0.923 & 1.170 & 1.313\\
                  & $\alpha=0.5$ & 1.067 & 1.017 & 0.856 & 1.159 & 1.340\\
                  & $\alpha=1$ (Theil) & 1.085 & 1.018 & 0.640 & 1.173 & 1.489\\
                  & $\alpha=1.5$ & 1.132 & 1.019 & --- & 1.224 & ---\\
                  & $\alpha=2$ & 1.292 & 1.014 & --- & 1.368 & ---\\
\bottomrule
\end{tabular}

\smallskip
\parbox{\textwidth}{\footnotesize All measures are computed from GB2
distributions fitted to PIP decile shares. Namibia uses consumption
surveys. The generalized entropy measure at $\alpha=0$ coincides with the
Atkinson measure at $\varepsilon=1$. ---: not reported when $aq\leq\alpha+0.5$ for either fitted distribution,
to avoid estimates based on moments close to their existence boundary. Sweden 2019; United States 2019; Brazil 2020.}
\end{table}

In the generalized Gini and Atkinson families a higher parameter gives
more weight to low incomes. For the US--Sweden comparison in Table~\ref{tab:params},
the measure rises with the parameter; such monotonicity is not guaranteed
in general. For example, US
inequality relative to Sweden's rises from $1.13$ at $\delta=1.5$ to $1.38$
at $\delta=4$, and from $1.08$ at $\varepsilon=0.5$ to $1.41$ at
$\varepsilon=2$. The increase in US inequality over 1974--2001 is less
sensitive to these parameters, rising from $1.04$ at $\varepsilon=0.5$ to
$1.10$ at $\varepsilon=2$.

Within the generalized entropy family, higher values of $\alpha$ increase
the relative sensitivity of the measure to transfers among higher-income
individuals. Over 1974--2001 the US measure rises from $1.063$ at
$\alpha=0$ to $1.085$ at $\alpha=1$ and $1.292$ at $\alpha=2$.
At $\alpha=2$, the rise in inequality is equivalent to a reduction of
approximately 23{\%} in all incomes. For 2002--2019, by contrast, the
measure varies little with $\alpha$.

Namibia between 2003 and 2015 is a case in which the Lorenz curves cross.
The consumption share of the richest decile fell from 54.8{\%} to 47.3{\%}, and
measures that give more weight to the top show a substantial fall in
inequality. The Theil-based measure from the fitted distributions is
$0.640$, although this value depends on a very heavy fitted upper tail in
2003 (a tail index of 1.55); computed from decile means it is $0.875$,
which is still equivalent to an increase of 14{\%} in all consumption levels.
The consumption share of the poorest decile, however, also fell, from 1.15{\%}
to 0.96{\%}, so that the measures that give most weight to the bottom show a much
smaller fall ($0.972$ at $\delta=4$) or an increase ($1.041$ at
$\varepsilon=2$, compared with $0.997$ when computed from decile means). The results for Namibia demonstrate that, when Lorenz curves cross, the
direction of measured inequality change can depend on both the inequality-measure
parameter and the estimation of the consumption distributions.

\subsection{Inequality in the European Union}

Proposition~\ref{prop:decomp} allows the change in EU-wide inequality to be
decomposed into between-country and within-country components.
Table~\ref{tab:eu} reports the decomposition for 25 member states between
2007 and 2018, based on national income surveys and PPP-adjusted
means.\footnote{The sample excludes Croatia, which has no survey for 2007,
Bulgaria, which has a comparability break within the period, and the
United Kingdom.} The between-country component is the change in
inequality that would have occurred if everyone had received the mean
income of their country.

\begin{table}[!htb]
\centering
\caption{EU-wide inequality change, 25 member states, 2007--2018}
\label{tab:eu}
\small
\begin{tabular}{@{}lrrrrrrr@{}}
\toprule
 & \multicolumn{3}{c}{Measure} & \multicolumn{3}{c}{Equivalent change in incomes (\%)} & Welfare-eq.\\
\cmidrule(lr){2-4}\cmidrule(lr){5-7}
 & EU-wide & Between & Within & EU-wide & Between & Within & growth (\%)\\
\midrule
$\alpha=0$ & 0.971 & 0.967 & 1.004 & $+3.0$ & $+3.4$ & $-0.4$ & 11.6\\
$\alpha=0.5$ & 0.977 & 0.975 & 1.003 & $+2.3$ & $+2.6$ & $-0.3$ & 10.9\\
$\alpha=1$ (Theil) & 0.980 & 0.980 & 1.000 & $+2.0$ & $+2.0$ & 0.0 & 10.5\\
$\alpha=1.5$ & 0.981 & 0.984 & 0.997 & $+1.9$ & $+1.6$ & $+0.3$ & 10.4\\
$\alpha=2$ & 0.983 & 0.987 & 0.996 & $+1.7$ & $+1.3$ & $+0.4$ & 10.2\\
\bottomrule
\end{tabular}

\smallskip
\parbox{\textwidth}{\footnotesize EU-wide measure $=$ between $\times$
within (Proposition~\ref{prop:decomp}). Equivalent percentage changes
are not exactly additive. Equivalent change:
$100(1/\ind-1)$. Mean income grew by 8.3{\%}. Welfare-eq.\ growth
is calculated as $\bigl[\mu(y)/\mu(x)\bigr]/\ind(x,y)-1$, expressed as a
percentage.}
\end{table}

The EU-wide Theil index fell by 8.1{\%} over the period, almost entirely
because of convergence in mean incomes between member states. At
$\alpha=1$, the fall in EU-wide inequality is equivalent to an increase
of 2.0{\%} in all incomes, with a negligible change in the within-country
component. At $\alpha=0$, the between-country component is equivalent
to an increase of 3.4{\%} in all incomes, partly offset by an increase
in the within-country component equivalent to a reduction of 0.4{\%} in
all incomes. At $\alpha=1.5$ and $\alpha=2$, the within-country component
is also below one, reinforcing the effect of convergence between countries.
The fall in EU-wide inequality is equivalent to an increase of between
1.7 and 3.0{\%} in all incomes across the parameter values considered.
The between-country component depends only on country means and population
shares, not on the fitted distributions.

\subsection{Comparison of the Gini- and Theil-based measures}

A notable feature of the results in Tables~\ref{tab:us} and~\ref{tab:space} is the close agreement between the Gini- and Theil-based measures of inequality change in several comparisons, despite substantially different percentage changes in the underlying indices. Let $g$ and $t$ denote the proportional changes in the Gini and Theil indices, respectively. For small changes in inequality, it follows from Section~3 that
\[
\ind_G-1\approx\frac{G(x)}{1-G(x)}g,
\qquad
\ind_T-1\approx T(x)t.
\]
Thus, the two measures are approximately equal when
\[
\frac{t}{g}\approx\frac{G(x)}{T(x)[1-G(x)]}.
\]
For the United States, evaluating the right-hand side using the 1974 data gives 2.47. The observed ratio on the left-hand side over 1974--2001 is also $36.8/14.9\approx 2.47$, accounting, to a first-order approximation, for the close agreement between the two measures.

The two measures do not, however, necessarily agree. Their differences can be understood by examining their responses to income transfers. For a small transfer $h$ from a richer individual $j$ to a poorer individual $i$ that leaves income ranks unchanged, with total income $S$, population size $N$ and ranks $r_i<r_j$,
\[
\frac{d\log\ind_T}{dh}
=-\frac{1}{S}\log\frac{y_j}{y_i},
\]
\[
\frac{d\log\ind_G}{dh}
=-\frac{2(r_j-r_i)}{NS[1-G(y)]}.
\]
For a given income vector $y$, the marginal response of the Gini-based measure to a transfer depends on the rank distance between the two individuals, whereas that of the Theil-based measure depends on their income ratio. The two measures can therefore differ substantially when income ratios are large among individuals close in rank. The results for Namibia illustrate the importance of this distinction and the sensitivity of the Theil-based measure to the estimation of the upper tail.

\section{Conclusion}
\label{sec:conclusion}

This paper develops an axiomatic framework for measuring changes in income inequality in terms of their effects on social welfare. The analysis shows that expressing changes in inequality in terms of equivalent proportional changes in income can lead to a different assessment of their magnitude from that suggested by percentage changes in conventional inequality indices. In particular, large differences between percentage changes in the Gini and Theil indices need not translate into large differences between the corresponding measures of inequality change. This finding is important for the interpretation of empirical studies that use different inequality indices.

The proposed measures can be used to construct consistent time series of inequality change and to compare the magnitude of changes across countries and periods. Such comparisons would enable us to assess not only the direction of inequality change but also the relative rates at which inequality is changing. The decomposition of inequality change provides a basis for examining the contributions of changes in inequality within and between regions and population groups. A further avenue for research is to investigate statistical inference procedures for the proposed measures under both thin-tailed and heavy-tailed settings.

\textbf{Declaration of Generative AI Use}: During the preparation of this work, the authors used GPT-6 to assist in drafting the text. After using this tool, the authors substantially reviewed and edited the content as needed and take full responsibility for the content of the publication. The research idea, derivations, and computations are the work of the authors.

\end{document}